\documentclass[12pt,a4paper]{revtex4-2}
\usepackage[utf8x]{inputenc}
\usepackage{ucs}
\usepackage[english]{babel}
\usepackage{amsmath}
\usepackage{amsfonts}
\usepackage{amssymb}
\usepackage{graphicx}
\usepackage[left=2cm,right=2cm,top=2cm,bottom=2cm]{geometry}

\usepackage{indentfirst}

\newcommand{\mcP}{\mathcal{P}}
\newcommand{\mcQ}{\mathcal{Q}}
\newcommand{\mcL}{\mathcal{L}}

\begin{document}
\title{The stochastic--quantum correspondence as a projection from quantum to classical variables}

\author{S.S. Seidov}
\affiliation{HSE University, Moscow, Russia, alikseidov@yandex.ru}

\begin{abstract}
The stochastic--quantum correspondence theorem establishes the correspondence between the Markovian quantum dynamics in the Hilbert space and the non--Markovian unistochastic dynamics in the space of classical probability vectors. In the present manuscript the correspondence is demonstrated using the Mori--Nakajima--Zwanzig projection of the quantum equations of motion onto the classical manifold. This leads to a generalization of the stochastic--quantum correspondence theorem to the case of initially non--diagonal quantum states and to the derivation of dynamical master equations for the classical probability vector and the unistochastic matrix. The results allow the stochastic--quantum correspondence to be formulated as a dynamical theory of quantum systems and shed light on its physical meaning by presenting it as the dynamics of resolved classical variables influenced by unresolved quantum ones.
\end{abstract}

\maketitle

\section{Introduction}
The dynamics of a quantum system is usually formulated in terms of complex probability amplitudes $\psi_n$, whose squared moduli define the probabilities of finding the system in a given set of pointer states $\{|n \rangle \}$. However, one may wonder whether it is possible to reformulate the quantum mechanics in terms of the classical probabilities $p_n = |\psi_n|^2$, such that $0 \leqslant p_n \leqslant 1$. This was done in \cite{barandes_stochastic-quantum_2023, barandes_stochastic-quantum_2025} through the formulation of the stochastic--quantum correspondence and the stochastic--quantum theorem. 

The theorem considers the unitary dynamics of a quantum system with a diagonal initial state. According to the theorem, the time dependence of the probability vector $p = (p_1 \ldots p_N)^T$ is governed by the equation
\begin{equation}\label{eq:p}
p(t) = \Gamma(t) p(0).
\end{equation} 
If the quantum dynamics is unitary, the matrix $\Gamma(t)$ is unistochastic, i.e.
\begin{equation}
\begin{aligned}
&\sum_i \Gamma_{ij}(t) = \sum_j \Gamma_{ij}(t) = 1\\
&\Gamma_{ij}(t) = |\Theta_{ij}(t)|^2,
\end{aligned}
\end{equation}
where $\Theta(t)$ is the unitary matrix. For unitary Hamiltonian dynamics $\Theta(t) = \exp\{-i H t\}$, i.e. $\Theta(t)$ is the evolution operator.

An important property of the unistochastic quantum dynamics is its non--Markovian and indivisible character. In particular, this means that in general the unistochastic matrix cannot be represented as $\Gamma(t) = \Gamma(t - t') \Gamma(t')$ for an arbitrary intermediate time $t'$. This is in contrast to the traditional formulation of quantum mechanics, in which the dynamics of the density matrix is Markovian. For example, the quantum evolution operator has the property $U(t) = U(t - t') U(t')$. As discussed in \cite{gillespie_why_1994}, the general stochastic modelling of quantum processes is non--Markovian.

The stochastic--quantum correspondence, as stated in the original papers \cite{barandes_stochastic-quantum_2023, barandes_stochastic-quantum_2025}, is not a dynamical, but a kinematical theory. Namely, the equations, defining the dynamics of the probability vector $p(t)$ and the unistochastic matrix $\Gamma(t)$, are not derived. In the present manuscript the theory is reformulated dynamically. This is done by noting that non--Markovian dynamics is a hallmark of separating the dynamical variables into relevant and hidden ones, with a subsequent projection of the equations of motion on the relevant manifold. In particular, the diagonal elements of the density matrix are considered to be the relevant variables and the non--diagonal elements are treated as hidden. Then the Mori--Zwanzig projection technique \cite{zwanzig_nonequilibrium_2001, breuer_theory_2007} (its particular application to the density matrix --- the Nakajima--Zwanzig projection \cite{nakajima_quantum_1958}) is used to obtain the equations of motion for the relevant variables. The result is a generalization of (\ref{eq:p}) to the case of an initially non--diagonal state and non--unitary dynamics in form of an integro--differential master equation. In an analogous way, the master equation for $\Gamma(t)$ is derived. Its formal solution allows one to explicitly separate the Markovian and non--Markovian contributions to the dynamics. Finally, the results are used to develop a simple phenomenological model of the measurement of the two--level system.

\section{Derivation via the Mori--Zwanzig projection}
Non--Markovianity of the dynamics is a typical signature of the result of a Mori--Zwanzig type projection of some original equations of motion. Since the stochastic--quantum approach focuses solely on the dynamics of the diagonal elements of the density matrix, this motivates an attempt to derive the stochastic--quantum theorem by projecting the quantum equations of motion. This means that one separates the equations for the diagonal and off--diagonal matrix elements, formally solves the latter and substitutes the solution into the former. The result is a non--Markovian integro--differential equation, in which the integral kernel arises from the dynamics of the hidden off--diagonal matrix elements. This memory kernel accounts for the dependence of the resolved dynamics on its previous history. In the unitary case, this is consistent with the generic failure of the composition law for the unistochastic matrix $\Gamma(t)$.

\subsection{The original theorem for the diagonal initial state and unitary dynamics}
The complete Mori--Zwanzig derivation is presented in the next section. Here we perform a straightforward projection calculation that reproduces the original statement (\ref{eq:p}) of the stochastic--quantum  theorem. First, let us introduce a projection operator $\mcP$ that extracts the diagonal elements of an operator $A$ in the basis $\{|n \rangle \}$:
\begin{equation}
\mcP A = \sum_n \langle n| A| n \rangle |n \rangle \langle n| = \sum_n A_{nn} |n \rangle \langle n|.
\end{equation}
This is a linear and idempotent projection, i.e. $\mcP^2 = \mcP$. Accordingly, there exists an operator $\mcQ = 1 - \mcP$ that sets the diagonal elements of $A$ to zero:
\begin{equation}
\mcQ A = A - \sum_n A_{nn} |n \rangle \langle n|.
\end{equation}
Applying this to $\rho(t) = U(t) \rho(0) U(t)^\dagger$ leads to the equation for the diagonal elements of the density matrix $[\mcP \rho(t)]_{nn} = p_n(t)$:
\begin{equation}\label{eq:PrhoP}
\mcP \rho(t)=  \mcP U(t)\rho(0) U^\dagger(t).
\end{equation}
The assumption of the stochastic--quantum theorem is that the initial density matrix is diagonal in the basis $\{|n \rangle \}$, i.e. $\rho(0) = \sum\limits_n p_n(0) |n \rangle \langle n|$. Then (\ref{eq:PrhoP}) simplifies to
\begin{equation}
\sum_n p_n(t) |n \rangle \langle n| = \sum_{nm} |U_{nm}(t)|^2 p_m(0)| n \rangle \langle n|.
\end{equation}
Thus the probabilities $p_n(t)$ evolve in time as
\begin{equation}
p_n(t) = \sum_m |U_{nm}(t)|^2 p_m(0),
\end{equation}
which reproduces the stochastic--quantum theorem (\ref{eq:p}).

\subsection{The dynamical theory of the stochastic--quantum correspondence}
The dynamical reformulation of the stochastic--quantum theorem is achieved by applying the Mori--Zwanzig projection technique \cite{zwanzig_nonequilibrium_2001, breuer_theory_2007} to the Liouville equation of motion for the density matrix, which is called the Nakajima--Zwanzig projection \citep{nakajima_quantum_1958} for this particular case (throughout the manuscript the time--independent Liouvillians will be considered). So, the starting point is
\begin{equation}
\dot\rho(t) = \mcL \rho(t) = \mcL (\mcQ + \mcP) \rho(t).
\end{equation}
Projecting with $\mcP$ and $\mcQ$ from the left gives two equations
\begin{equation}
\begin{aligned}
&\mcP \dot \rho = \mcP \mcL \mcP \rho + \mcP \mcL \mcQ \rho = [\mcP \mcL \mcP] \mcP \rho + [\mcP \mcL \mcQ] \mcQ \rho\\
&\mcQ \dot \rho = \mcQ \mcL \mcP \rho + \mcQ \mcL \mcQ \rho = [\mcQ \mcL \mcP] \mcP \rho + [\mcQ \mcL \mcQ] \mcQ \rho.
\end{aligned}
\end{equation}
Here we have also used that $\mcP^2 = \mcP$ and $\mcQ^2 = \mcQ$. The formal solution of the second equation is
\begin{equation}\label{eq:Qrho}
\mcQ \rho(t) = e^{\mcQ \mcL \mcQ t} \mcQ \rho(0) + \int\limits_0^t e^{\mcQ \mcL \mcQ (t - \tau)} [\mcQ \mcL \mcP] \mcP \rho(\tau) d\tau.
\end{equation}
Substitution into the first equation gives the closed equation of motion for the diagonal elements of the density matrix:
\begin{equation}\label{eq:dtPrho}
\begin{aligned}
&\dot p(t) = \Omega p(t) + \eta(t) + \int\limits_0^t K(t - \tau) p(\tau) d\tau\\
&p(t) = \operatorname{diag} [\mcP \rho(t)]\\
&\Omega =  \mcP \mcL \mcP\\
&\eta(t) = [\mcP \mcL \mcQ] \mcQ e^{\mcQ \mcL \mcQ t} \mcQ \rho(0)\\
&K(t) = [\mcP \mcL \mcQ] e^{\mcQ \mcL \mcQ t} [\mcQ \mcL \mcP].
\end{aligned}
\end{equation}
Here the same symbols $\Omega$, $K(t)$ and $\eta(t)$ are used for their representations in the space of probability vectors. This is a master equation, typical of open system--bath models in statistical physics. In the stochastic--quantum correspondence approach, the hidden off--diagonal elements of the density matrix play the role of the bath for the resolved diagonal matrix elements. Their influence, i.e. the quantum coherences, induces non--Markovianity in the classical sector. 

The assumptions made in the derivation are the time--independence of the Liouvillian and the discreteness of the configuration space with the existence of a discrete orthonormal basis defining the projection. The first leads to the difference kernel $K(t - \tau)$ in the equation, whereas the time--dependent Liouvillian would introduce a genuine two--time kernel. The second assumption is more significant and, in fact, raises an important issue for the entire formalism: continuous families of quantum states, such as coherent states, are generally non--orthogonal and may be overcomplete. Consequently, the decomposition of a density operator into diagonal and off--diagonal contributions with respect to such a family is not unique, and the above projection cannot be directly generalized by replacing the discrete sum with an integral. The same issue arises in the original formulation of the stochastic--quantum theorem \cite{calvo_stochasticquantum_2026}. Under these assumptions, (\ref{eq:dtPrho}) presents a generalization of the stochastic--quantum theorem to the case of non--unitary dynamics and a non--diagonal initial state. 

The non--diagonality of the initial state leads to the appearance of a non--autonomous term $\eta(t)$. If the initial state is diagonal, then $\mcQ \rho(0) = 0$ and, accordingly, $\eta(t) = 0$. Strictly speaking, for $\eta(t) \neq 0$ the dynamics is not stochastic, but affine. It is important to note that the Markovian contribution $\Omega p(t)$ vanishes, if $\Omega = \mcP \mcL \mcP = 0$ and for unitary dynamics this is exactly the case. Indeed, the unitary Liouvillian is $\mcL = -i[H, \cdot]$ and the commutator of the Hamiltonian with any diagonal matrix itself has zero diagonal, which results in zero projection $\mcP [H, \rho]$. For a general completely positive and trace--preserving (CPTP) quantum evolution, the projected evolution of initially diagonal states is stochastic, although it need not be unistochastic. 

\subsection{Equation for $\Gamma(t)$}
The equation for $\Gamma(t)$ can also be derived by differentiating the equality $\Gamma(t) = \mcP e^{\mcL t} \mcP$ with respect to time:
\begin{equation}\label{eq:dt_Gamma}
\dot \Gamma(t) = \mcP \mcL e^{\mcL t} \mcP = \mcP \mcL \mcP e^{\mcL t} \mcP + \mcP \mcL \mcQ e^{\mcL t} \mcP.
\end{equation}
By computations, completely analogous to those in the previous section, the master equation
\begin{equation}\label{eq:Gamma_Langevin}
\dot \Gamma(t) = \Omega \Gamma(t) + \int\limits_0^t K(t - \tau) \Gamma(\tau) d\tau
\end{equation}
is obtained. The initial value is $\Gamma(0) = \mcP e^{0} \mcP = \mcP$, which is the identity operator $I_{\mcP}$ for vectors $p \in \operatorname{Ran} \mcP$. This equation allows one to verify by direct differentiation that the solution of (\ref{eq:dtPrho}) is
\begin{equation}\label{eq:p_gen}
p(t) = \Gamma(t) p(0) + \int\limits_0^t \Gamma(t - \tau) \eta(\tau) d\tau.
\end{equation}
The first term reproduces the stochastic--quantum correspondence theorem result (\ref{eq:p}) for the initially diagonal quantum state, for which $\eta(t) = 0$. The second term introduces a correction due to influence of quantum coherences, if the initial state was not diagonal.

Equation (\ref{eq:Gamma_Langevin}) allows us to study the properties of the matrix $\Gamma(t)$. In this equation the first term corresponds to the Markovian dynamics and the second --- to the non--Markovian memory effects. Integration with respect to time leads to
\begin{equation}
\Gamma(t) = e^{\Omega t} + \int\limits_0^t d\tau e^{\Omega(t-\tau)} \int\limits_0^\tau ds K(\tau - s) \Gamma(s). 
\end{equation}
Here the first term is the Markovian evolution operator. The Dyson series solution is then
\begin{equation}\label{eq:Gamma}
\begin{aligned}
&\Gamma(t) = \Gamma_0(t) + \sum_{n = 1}^\infty \mathcal{K}^n \Gamma_0(t)\\
&\Gamma_0(t) = e^{\Omega t}\\
&\mathcal{K} \Gamma_0(t) = \int\limits_0^t d\tau e^{\Omega(t-\tau)} \int\limits_0^\tau ds K(\tau - s) \Gamma_0(s).
\end{aligned}
\end{equation}
Thus, the matrix $\Gamma(t)$ admits a decomposition into the Markovian terms and non--Markovian memory terms. In the case of the unitary dynamics, $\Omega = 0$ and the Markovian contribution is trivially the identity.

\subsection{Division events}
In original formulation of the stochastic--quantum theorem, the division events occur when the quantum state becomes diagonal and the evolution (\ref{eq:p}) can be restarted from $t = t_\text{div}$, i.e. $p(t) = \Gamma(t - t_\text{div}) p(t_\text{div})$. The dynamical equations allow us to quantify this statement. Suppose that we separate the dynamics of the initially diagonal state between $t < T$ and $t \geqslant T$ for some arbitrary time $T$. Then, for $0 < t < T$ the equation of motion (\ref{eq:dtPrho}) contains no non--autonomous term $\eta(t)$. However, at $t = T$ the density matrix is generally non--diagonal, so for times $t \geqslant T$ the non--autonomous term is present. Formally,
\begin{equation}
\dot p(t) = \begin{cases}
\Omega p(t) + \displaystyle \int\limits_0^t K(t - \tau) p(\tau) d\tau, & t < T\\
\Omega p(t) + \eta_T(t) + \displaystyle \int\limits_T^t K(t - \tau) p(\tau) d\tau, & t \geqslant T.
\end{cases}
\end{equation}
This leads to the formal criterion of the division event: if the separation of the dynamics at $t = T$ still gives $\eta_T(t) = 0$ for the equation of motion at $t \geqslant T$, then at time $T$ the division event had occurred. 

It is important not to make the mistake of treating two equations for $p(t)$ as describing different dynamics. Their solutions coincide exactly, as the equations are related to the same physical system with unchanged $K(t)$ and $\Omega$. The different non--autonomous terms arise purely from different choice of the time, which is counted as initial. This condition then requires, by equating two branches,
\begin{equation}
\eta_T(t) = \int\limits_0^T K(t - \tau) p(\tau) d\tau.
\end{equation}
The result is consistent with (\ref{eq:Qrho}), if one multiplies it by $\mcP \mcL$ from the left and uses definitions in equation (\ref{eq:dtPrho}).

\section{A phenomenological measurement description}
Dynamical description of the measurement process is a long--standing open problem in quantum theory \cite{allahverdyan_understanding_2013, tomaz_quantum_2025}. One of the benefits of the stochastic--quantum correspondence is the possibility of developing a microscopic description of quantum measurement. In particular, a measurement requires the system under consideration, a measurement device and an external environment. At the moment, when the measurement event occurs, the states of the measured system and the measuring device become correlated. Next the interaction with the environment stabilizes the state of the device, which contains the measurement record. In this section we leave the microscopical description aside and consider a simple phenomenological model of the measurement of a two--level system within the developed formalism.

\subsection{Measurement of a two--level system}\label{sec:mes_TLS}
A two--level system is described by the probability vector
\begin{equation}
p_S(t) = \begin{pmatrix}
a(t) \\ 1 - a(t)
\end{pmatrix}.
\end{equation}
For the measurement of the two--level system we factorize the device state vector $p_D$ into a flag register and a memory register, i.e. $p_D = p_F \otimes p_M$ with $p_F$ describing the state of the flag and $p_M$ --- the state of the memory. The space of flag states is spanned by the ready state $p_F^r$ and the two pointer states $p_F^0$ and $p_F^1$:
\begin{equation}
\begin{aligned}
p_F^r = \begin{pmatrix}
1 \\ 0 \\ 0
\end{pmatrix} & &p_F^0 = \begin{pmatrix}
0 \\ 1 \\ 0
\end{pmatrix} & &p_F^1 = \begin{pmatrix}
0 \\ 0 \\ 1
\end{pmatrix}.
\end{aligned}
\end{equation}

The memory is described by a register, containing $N$ bits, so the corresponding vector is 
\begin{equation}
\begin{aligned}
&p_M = \pi_1 \otimes \ldots \otimes \pi_N\\
&\pi_i = \begin{pmatrix}
\alpha_i \\ 1 - \alpha_i
\end{pmatrix}.
\end{aligned}
\end{equation}
In the memory state space we distinguish two pointer states $p_M^0$ and $p_M^1$. These pointer states are multiple copies of the flag pointer state, which is the broadcasting of the measurement result \cite{zurek_decoherence_2003}: 
\begin{equation}
\begin{aligned}
p_M^0 = \begin{pmatrix}
1 \\ 0
\end{pmatrix}^{\otimes N} & &p_M^1 = \begin{pmatrix}
0 \\ 1
\end{pmatrix}^{\otimes N}.
\end{aligned}
\end{equation}
The  following criteria are required of the device dynamics:
\begin{enumerate}
\item The state $p_D = p_F^r \otimes p_M$ is stationary for any memory configuration $p_M$;
\item At the measurement moment, the state of the device becomes $p_D(t_m) = \big[a(t_m) p_F^0 + (1 - a(t_m)) p_F^1\big] \otimes p_M$;
\item Any state of the form $p_D = \big[a p_F^0 + (1 - a) p_F^1\big] \otimes p_M$ should relax to the state $p_\infty = p_F^r \otimes \big[a p_M^0 + (1 - a) p_M^1\big]$, which is stationary according to point 1;
\end{enumerate}
Altogether this describes the measurement scheme:
\begin{enumerate}
\item Before the measurement the device is in the ready state $p(t < t_m) = p_F^r \otimes
p_M$ with an arbitrary memory configuration $p_M$;
\item The measurement correlates the state of the flag register with the state of the two--level system: $p_F(t_m) = a(t_m) p_F^0 + \big[1 - a(t_m) \big] p_F^1$;
\item The subsequent autonomous dynamics of the device amplifies the measurement result by creating multiple copies of it in the memory register;
\item Simultaneously with the amplification, the flag relaxes to the ready state. Since any state of the device with the flag in the ready state is stationary, a robust measurement record is stored in the memory register.
\end{enumerate}

\subsection{Correlating the system and the device}
The first stage of the measurement process is the creation of correlation between the two--level system and the device flag, while leaving the memory of the device untouched. The resulting joint probability vector should be
\begin{equation}\label{eq:pSD_tm}
\begin{aligned}
&p_{SD}(t_m) = a(t_m) p_S^0 \otimes p_F^0 \otimes p_M + [1 - a(t_m)] p_S^1 \otimes p_F^1 \otimes p_M\\
&p_S(t_m) = \begin{pmatrix}
a(t_m) \\ 1 - a(t_m)
\end{pmatrix}.
\end{aligned}
\end{equation}
Then the marginalization over the system leads to the device vector
\begin{equation}\label{eq:pD_tm}
p_D(t_m) =  \big[a(t_m) p_F^0 + (1 - a(t_m)) p_F^1\big] \otimes p_M(t_m)
\end{equation}
as required by the measurement scheme proposed above.

This correlated state can be achieved in different ways. For example, one may choose the CNOT--gate in the system--flag state space, i.e. $\rho(t_m^+) = \operatorname{CNOT}_{SF} \rho(t_m^-) \operatorname{CNOT}_{SF}$. This approach leads to $\operatorname{diag}\rho(t_m^+) = p_{SD}(t_m)$, as required. The disadvantage is that this density matrix is not diagonal, so if one builds the description of the dynamics, starting from $t = t_m$ (as we are going to do further), a non--autonomous term $\eta(t)$ arises. In other words, the CNOT pulse--interaction does not produce a division event.

Another possibility is to design a dissipative quantum channel that drives the density matrix to the diagonal state $\rho(t_m) = \operatorname{diag} p_{SD}(t_m)$. This is a genuine division event, so no $\eta(t)$ appears in the equations, restarted at $t = t_m$. A time-homogeneous Lindblad semigroup with finite dephasing rates generally approaches the diagonal state only asymptotically at $t_m \rightarrow \infty$. Exact diagonalization at a finite time can instead be implemented by a suitable finite-time CPTP channel.

The simple model of the measuring device that will be considered in the next section, does not distinguish between $\eta = 0$ and $\eta \neq 0$, so the difference between the various correlation schemes will not be relevant. However, this distinction is worth mentioning for more complicated setups.

\subsection{The equation of motion of the device}
Next we have to construct a stochastic process for the device that relaxes the state (\ref{eq:pD_tm}) at the moment of measurement to the Born rule probability vector
\begin{equation}
p_D^\infty = p_F^r \otimes [a(t_m) p_M^0 + [1 - a(t_m)] p_M^1].
\end{equation}
The general equation of motion of the device is, according to (\ref{eq:dtPrho}),
\begin{equation}
\dot p_D(t) = \Omega_D p_D(t) + \eta_D(t) + \int\limits_0^t K_D(t - \tau) p_D(\tau) d \tau.
\end{equation}
As discussed in previous section, this equation may have $\eta_D(t) \neq 0$, because the density matrix $\rho(t_m)$ is not necessarily diagonal. However, we choose the simplest model of the device, in which the quantum dynamics is not present at all. Formally this means that we set $\mcP \mcL_D \mcQ = 0$ for the device Liouvillian. It then follows that $K_D (t) = 0$ and $\eta_D(t) = 0$. We must now construct the Markovian generator $\Omega_D$ that leads to the dynamics with the properties, described in section \ref{sec:mes_TLS}. Related to this approximation are the results of \cite{tarnowski_random_2021}, according to which strong decoherence due to coupling to the environment leads to Markovian classical limit of quantum generators.

\subsubsection{Markovian generator of the flag}
Let us start with the Markovian generator $\Omega_F$, describing the relaxation of the flag. It should have a stationary ready state vector $p_F^r$ as a stationary state and relax the vectors $p_F^{0,1}$ to $p_F^r$. In the ordering of states $\{r, 0, 1\}$ the matrix of the generator is
\begin{equation}
\Omega_F = \gamma_F \begin{pmatrix}
0 & 1 & 1\\
0 &-1 & 0\\
0 & 0 &-1
\end{pmatrix}.
\end{equation}
For the flag state vector it generates the dynamics
\begin{equation}
e^{\Omega_F t} \begin{pmatrix}
a \\ b \\ 1 - a -b
\end{pmatrix} = 
\begin{pmatrix}
1 - (1 - a) e^{-\gamma_F t}\\
b e^{-\gamma_F t}\\
(1 - a - b)e^{-\gamma_F t}
\end{pmatrix}.
\end{equation}
This is the relaxation to the ready vector $p_F^r = (1\ 0\ 0)_F^T$ at the rate $\gamma_F$.

\subsubsection{Markovian generator of the memory}
The dynamics of the memory consists of copying the flag pointer states into the $N$ memory cells. First, consider a single memory cell number $i$ with two states $p_0 = (1\ 0)^T$ and $p_1 = (0\ 1)^T$. The generators that transform an arbitrary state $p = (a\ b)^T$ of the cell into $p_0$ and $p_1$ are respectively
\begin{equation}
\begin{aligned}
&\gamma_M w_0 = \gamma_M \begin{pmatrix}
0 & 1\\
0 &-1
\end{pmatrix}& &\gamma_M w_1 = \gamma_M \begin{pmatrix}
-1 & 0\\
1& 0
\end{pmatrix}.
\end{aligned}
\end{equation}
The generated dynamics is
\begin{equation}
\begin{aligned}
&e^{\gamma_M w_0 t} \begin{pmatrix}
a \\ 1- a
\end{pmatrix} = \begin{pmatrix}
1 - (1 - a)e^{-\gamma_M t}\\
(1 - a) e^{-\gamma_M t}
\end{pmatrix}\\
&e^{\gamma_M w_1 t} \begin{pmatrix}
a \\ 1- a
\end{pmatrix} = \begin{pmatrix}
a e^{-\gamma_M t}\\
1 - a e^{-\gamma_M t}
\end{pmatrix}.
\end{aligned}
\end{equation}
The parameter $\gamma_M$ controls the rate at which the record is written. Consequently, the generators that drive all cells to $p_{0,1}$, are
\begin{equation}
\gamma_M W_{0,1} = \gamma_M \sum_{i = 1}^N 1_2^{\otimes (i-1)} \otimes w_{0,1} \otimes 1_2^{\otimes (N - i)}.
\end{equation}
Here $1_2$ is the $2 \times 2$ identity matrix in the state space of a single cell. It is worth noting that the memory pointer states $p_M^\alpha$ are the eigenvectors of $W_\alpha$ with the eigenvalue zero:
\begin{equation}\label{eq:WpM}
\gamma_M W_\alpha p_M^\alpha = 0.
\end{equation}

The writing to the memory is controlled by the state of the flag, so the complete generator of the memory is
\begin{equation}
\Omega_M = \gamma_M \Big\{p_F^0 \big[p_F^0 \big]^T \otimes W_0 + p_F^1 \big[p_F^1 \big]^T \otimes W_1 + p_F^r \big[p_F^r \big]^T \otimes 0_M \Big\}.
\end{equation}
In the last term $0_M$ is the all--zero matrix in the memory space. It is written explicitly to emphasize that the ready state of the flag does not affect the memory.

\subsubsection{The complete generator of the device and the result of the measurement}
Altogether, the complete generator determining the post--measurement dynamics of the device, is the sum
\begin{equation}
\Omega_D = \Omega_M + \Omega_F \otimes 1_M.
\end{equation}
In block--matrix form in the flag state space with the ordering $\{r, 0, 1\}$, the generator is
\begin{equation}\label{eq:Omega_D}
\Omega_D = \begin{pmatrix}
0 & \gamma_F & \gamma_F\\
0 & \gamma_M W_0 - \gamma_F & 0\\
0 & 0 & \gamma_M W_1 - \gamma_F 
\end{pmatrix}.
\end{equation}
The terms $\gamma_F$ are understood as diagonal matrices $\gamma_F 1_M$ in the memory state space. The matrix exponential is then
\begin{equation}
\begin{aligned}
&e^{\Omega_D t} = \begin{pmatrix}
1 & \Phi_0(t) & \Phi_1(t)\\
0 & e^{(\gamma_M W_0 - \gamma_F)t} & 0\\
0 & 0 & e^{(\gamma_M W_1 - \gamma_F)t}
\end{pmatrix}\\
& \Phi_\alpha = \gamma_F \frac{e^{(\gamma_M W_\alpha - \gamma_F) t} - 1}{\gamma_M W_\alpha - \gamma_F}.
\end{aligned}
\end{equation}
The denominator in $\Phi_\alpha$ is understood as an inverse operator (since the numerator and the denominator commute, no ordering ambiguity arises). For the measurement moment state (\ref{eq:pD_tm}) this gives the post--measurement state of the device
\begin{equation}
\begin{aligned}
p_D(t) = e^{\Omega_D t} \begin{pmatrix}
0 \\ a \\ (1 - a) 
\end{pmatrix} p_M(t_m) = \begin{pmatrix}
a \Phi_0(t) + (1 - a) \Phi_1(t) \\
a e^{(\gamma_M W_0 - \gamma_F)t}\\
(1 - a) e^{(\gamma_M W_1 - \gamma_F)t}
\end{pmatrix} p_M(t_m).
\end{aligned}
\end{equation}
The state of the memory is obtained by marginalizing over the state of the flag, which consists in summing up all the vector components above:
\begin{equation}
\begin{aligned}
p_M(t) &= \Bigg\{ a \left[ \Phi_0(t) + e^{(\gamma_M W_0 - \gamma_F)t} \right] + (1 - a)\left[ \Phi_1(t) + e^{(\gamma_M W_1 - \gamma_F)t} \right] \Bigg\}p_M(t_m) =\\
&= \Bigg\{ a \frac{\gamma_M W_{0} e^{(\gamma_M W_{0} - \gamma_F) t} - \gamma_F}{\gamma_M W_{0} - \gamma_F} + (1 - a)  \frac{\gamma_M W_{1} e^{(\gamma_M W_{1} - \gamma_F) t} - \gamma_F}{\gamma_M W_{1} - \gamma_F} \Bigg\} p_M(t_m).
\end{aligned}
\end{equation}
The measurement record is the limiting state at $t \rightarrow \infty$. The operators $e^{\gamma_M W_\alpha t}$ are bounded and $e^{-\gamma_F t}$ decays to zero, so the exponentials drop out. This leads to
\begin{equation}\label{eq:pM_record}
\begin{aligned}
&p_M(\infty) = \frac{a}{1 - r W_0}p_M(t_m) + \frac{1 - a}{1 - r W_1} p_M(t_m)\\
&r = \frac{\gamma_M}{\gamma_F}.
\end{aligned}
\end{equation}
To proceed, we exploit the spectral properties of $W_\alpha$. These are Markovian generators, so their eigenvalues $\lambda_n^\alpha$ are non--positive: $\lambda_n^\alpha \leqslant 0$. The eigenvectors, corresponding to $\lambda_0^\alpha = 0$, are the memory pointer states $p_M^\alpha$, as mentioned in (\ref{eq:WpM}), so the eigenvalues of the remaining eigenvectors satisfy $\lambda_{n>0}^\alpha < 0$. Let us write the memory vector at $t_m$ as a linear combination of the eigenvectors of $W_\alpha$:
\begin{equation}
\begin{aligned}
&p_M(t_m) = \sum_n c^\alpha_n v^\alpha_n\\
&W_\alpha v^\alpha_n = \lambda^\alpha_n v^\alpha_n\\
&v^\alpha_0 = p_M^\alpha\\
&\lambda_0^\alpha = 0.
\end{aligned}
\end{equation}
Then the action of the operator $(1 - r W_\alpha)^{-1}$ on $p_M(t_m)$ becomes easy to calculate:
\begin{equation}
\frac{1}{1 - r W_\alpha }p_M(t_m) = \sum_n \frac{c^\alpha_n}{1 - r \lambda_n^\alpha} v^\alpha_n = c^\alpha_0 p_M^\alpha + \sum_{n \neq 0} \frac{c^\alpha_n}{1 + r |\lambda_n^\alpha|} v^\alpha_n.
\end{equation}
From the normalization of the pointer state vector $p_M^\alpha$ it follows that $c^\alpha_0 = 1$. Indeed, $c^\alpha_0 = \chi^T p_M$, where $\chi^T$ is the left eigenvector of $W_\alpha$ with eigenvalue $0$ (the index $\alpha$ for $\chi^T$ is dropped because $\chi^T$ is the same for both $W_\alpha$): $\chi^T W_\alpha = 0$. Because $W_\alpha$ are the Markovian generators, $\chi^T = (1 \ldots 1)$, i.e. is the all--ones vector. So, $c_0^\alpha = \chi^T p_M = \sum_i (p_M)_i = 1$.

Altogether, this allows us to express the measurement record vector (\ref{eq:pM_record}) as 
\begin{equation}\label{eq:mes_rec}
p_M(\infty) = a p_M^0 + (1 - a) p_M^1 + a \sum_{n \neq 0} \frac{c^0_n}{1 + r |\lambda_n^0|} v_n^0 + (1 - a) \sum_{n \neq 0} \frac{c^1_n}{1 + r |\lambda_n^1|} v_n^1.
\end{equation}
The first two terms correspond to the ideal measurement result according to the Born rule and the last two terms represent the measurement error. Recall that $r = \gamma_M/\gamma_F$ is the ratio between the memory broadcasting rate and the flag relaxation rate. If the broadcasting is fast, compared to the relaxation of the flag, then $r \rightarrow \infty$ and the measurement error vanishes. In contrast, a slow memory does not produce a correct measurement record before the flag has relaxed.

\section{Discussion}
The main result of the manuscript is the representation of the stochastic--quantum correspondence as a dynamical theory. The obtained equations for the probability vector $p(t)$ and the projected propagator $\Gamma(t)$ are exact. The Mori--Nakajima--Zwanzig projection derivation reveals its deeper connection with the traditional quantum mechanics beyond the merely mathematical fact: the non--Markovianity and indivisibility arise from the influence of the hidden quantum coherences on the classical manifold. The projection also leads to a natural generalization of the theorem to the case of non--diagonal initial states, in which a non--autonomous driving appears, see (\ref{eq:p_gen}). Another result of the derivation is the Markovian/non--Markovian decomposition of the matrix $\Gamma(t)$ in (\ref{eq:Gamma}). It is demonstrated that the Markovian contribution to the stochastic dynamics is connected with the non--unitarity of the underlying quantum dynamics. Non--unitarity allows $\Omega \neq 0$ and hence a Markovian contribution, although it does not guarantee it.

An intriguing feature of the stochastic--quantum correspondence is its applicability to the problem of quantum measurement. This motivated the use of the dynamical stochastic--quantum theory developed here to build a simple model of quantum measurement. Although quite primitive (the creation of the correlated state is discussed superficially without the microscopic derivation and the simplest Markovian device is chosen), this model has several advantages. First, it demonstrates that it is in principle possible to design a dynamical process within the stochastic--quantum approach that drives the measurement device to the state, corresponding to the Born rule. Second, it describes not only the result of the ideal measurement, but also the error due to the finite rates of memory writing and of the device relaxation to the ready state. Finally, the model touches an important issue in the overall stochastic--quantum approach --- the arbitrariness of the pointer basis and the projection $\mcP$. In the proposed measurement scheme, a natural choice of the pointer basis is the basis, formed by the states that are invariant under the interaction with the measuring device and the environment. This motivates a connection between the choice of the pointer basis and the einselection process \cite{zurek_decoherence_2003, zurek_decoherence_1998, schlosshauer_decoherence_2005}.

Constructing an appropriate projection for continuous resolved variables is an important open extension. In the continuous spaces, like for example in the classical phase--space, the construction of the operator $\mcP$ is not trivial and requires a careful choice of the resolved variables. However, such systems are of significant interest in the fields of quantum--classical correspondence and quantum chaos. The stochastic--quantum correspondence approach does not draw a sharp border between the quantum and classical worlds, so it may prove fruitful, when applied to these problems. An approach to the quantum--to--classical transition was proposed in \cite{kofler_classical_2007, bibak_classical_2025}: the classicalization map is defined via the coarse--graining of the phase of the system. An interesting theoretical investigation would be the connection with the stochastic--quantum correspondence via defining the projection from the sharply resolved phase space in quantum limit to the coarse--grained phase space in classical limit.

Another question, which is left outside the scope of the present manuscript, concerns the stochastic unraveling of the obtained master equations. It is well known that certain master equations admit a stochastic representation in terms of underlying stochastic processes. A familiar example is provided by Monte Carlo quantum trajectories \cite{breuer_theory_2007}, in which stochastic pure--state evolutions reproduce the density--matrix dynamics upon ensemble averaging. Such unravelings are commonly regarded as mathematical tools for the numerical solution of quantum master equations \cite{kleinekathofer_stochastic_2002, breuer_genuine_2004, piilo_open_2009}, and their particular form is generally not unique. The stochastic--quantum correspondence developed here raises a further question: could such a stochastic representation have a more fundamental physical meaning, describing an objective stochastic process occurring in nature, rather than merely providing a convenient mathematical description of the quantum dynamics?

\bibliography{biblio}

\end{document}